\RequirePackage{fix-cm}
\PassOptionsToPackage{dvipsnames}{xcolor}
\documentclass[ProofPDF]{Styles/Jnls-Template-V3}

\usepackage{amsmath}
\usepackage{makecell,pifont,csquotes,siunitx}
\usepackage[capitalize,nameinlink]{cleveref}
\newcommand{\cmark}{\ding{51}}  %
\newcommand{\xmark}{$\times$}
\newcommand{\ist}{Inter-Stem Transformer}
\newcommand{\yes}{\textcolor{ForestGreen}{\ding{51}}}
\newcommand{\no}{\textcolor{Red}{\ding{55}}}
\newcommand{\modelname}{InterStem}
\DeclareRobustCommand{\multiset}{\textsc{MultiSet}}
\DeclareRobustCommand{\sbdgp}{\ensuremath{\text{\textsc{slakh}}_{\mathrm{BDGP}}}}
\newcommand{\srope}{Source-shared RoPE}
\newcommand{\sropeabb}{SRoPE}

\DeclareMathOperator*{\argmin}{arg\,min}
\newcommand{\zctx}{z^{\mathrm{ctx}}}
\newcommand{\xctx}{x^{\mathrm{ctx}}}
\newcommand{\ctask}{c^{{\mathrm{task}}}}
\newcommand{\cprompt}{c^{\mathrm{sem}}}

\newcommand{\gentask}{\text{\texttt{<gen>}}}
\newcommand{\septask}{\text{\texttt{<sep>}}}

\NewDocumentCommand{\ztm}{O{\tau} O{m}}{
  z_{#1,#2}
}
\NewDocumentCommand{\hztm}{O{\tau} O{m}}{
  \hat{z}_{#1,#2}
}

\newcommand{\condset}{\mathcal{C}}

\DeclareRobustCommand{\cclmix}{$\text{COCOLA}_{\text{mix}}$}

\hypersetup{draft=false, colorlinks, citecolor=black, linkcolor=black, urlcolor=black}

\newif\ifreview
\reviewfalse
\makeatletter
\renewcommand{\printartdetails}{}%
\makeatother
\RenewDocumentEnvironment{howtocite}{+b}{}{}
\ifreview
  \hypersetup{pdfauthor={Anonymous},
    pdftitle={InterStem: Joint Variable-Stem Modeling for Simultaneous Music Generation and Separation}}
\fi

\begin{document}
\jname{Transactions of the International Society for Music Information Retrieval}
\jvol{}
\jissue{}
\jmonth{}
\jyear{}
\jid{}
\artid{}
\filename{main}
\def\MSFirstPage{\pageref{startPage_Label}}
\def\MSLastPage{\pageref{endPage_Label}}
\label{startPage_Label}
\title{InterStem: Joint Variable-Stem Modeling for Simultaneous Music Generation and Separation}
\articletype{RESEARCH ARTICLE}

\ifreview
  \author[1]{Anonymous}
  \howtociteauthor[1]{Anonymous}
  \rhauthor[1]{Anonymous}
\else
  \hypersetup{pdfauthor={Yunkee Chae, Christoph Boeddeker, Yoshiki Masuyama, Julius Richter, Gordon Wichern, Jonathan Le Roux},
  pdftitle={InterStem: Joint Variable-Stem Modeling for Simultaneous Music Generation and Separation}}
\newcommand{\chaemark}{**}
\author[1]{Yunkee Chae\chaemark}
\howtociteauthor[1]{Y. Chae}
\rhauthor[1]{Y. Chae}
\author[2]{Christoph Boeddeker}
\howtociteauthor[2]{C. Boeddeker}
\rhauthor[2]{C. Boeddeker}
\author[3]{Yoshiki Masuyama}
\howtociteauthor[3]{Y. Masuyama}
\rhauthor[3]{Y. Masuyama}
\author[4]{Julius Richter}
\howtociteauthor[4]{J. Richter}
\rhauthor[4]{J. Richter}
\author[5]{Gordon Wichern}
\howtociteauthor[5]{G. Wichern}
\rhauthor[5]{G. Wichern}
\author[6]{Jonathan Le Roux}
\howtociteauthor[6]{J. Le Roux}
\rhauthor[6]{J. Le Roux}
\aff[1]{Mitsubishi Electric Research Laboratories (MERL), Cambridge, MA, USA; Seoul National University, Seoul, Republic of Korea}
\aff[2]{Mitsubishi Electric Research Laboratories (MERL), Cambridge, MA, USA}
\aff[3]{Mitsubishi Electric Research Laboratories (MERL), Cambridge, MA, USA}
\aff[4]{Mitsubishi Electric Research Laboratories (MERL), Cambridge, MA, USA}
\aff[5]{Mitsubishi Electric Research Laboratories (MERL), Cambridge, MA, USA; Corresponding author: \href{mailto:wichern@merl.com}{wichern@merl.com}}
\aff[6]{Mitsubishi Electric Research Laboratories (MERL), Cambridge, MA, USA}
\afflnote{*Author affiliations can be found in the back matter of this article\newline **This work was performed while Y.~Chae was an intern at MERL. He is now with Moises.}

\fi

\begin{abstract}[ABSTRACT]
Recent unified models for multi-track music generation and source separation typically assume a fixed, small number of stems or generate each stem sequentially with iterative conditioning updates, introducing additional computational overhead.
We propose InterStem, a unified latent diffusion framework that goes beyond predefined stem sets by jointly modeling stems to support total generation, partial generation, and source separation for a variable number of stems.
A single weight-shared Diffusion Transformer denoises a variable-size set of stem latents simultaneously, avoiding sequential per-stem iteration.
To promote coherence across parallel stems, we introduce an Inter-Stem Transformer (IST) layer, which enables explicit information exchange across stems during denoising.
Across diverse multi-track datasets, InterStem achieves superior or competitive performance with fewer parameters and lower inference compute than existing unified baselines.
\end{abstract}


\maketitle
\pagestyle{plain}

\section{Introduction}
Generative music modeling has achieved remarkable progress, evolving from symbolic melody synthesis~\citep{roberts2018hierarchical_melody, wu2019hierarchical_melody} to high-fidelity, long-form audio generation~\citep{evans2024stableaudio_fast, evans2024stableaudio_long, evans2025stableaudio_open, gdmlyria2025livemusicmodel, gong2025ace, gong2026ace15, yuan2026yue, novack2025presto}.
While recent models can generate realistic musical mixtures, most systems still produce a single mixed track as the final output.
In many production workflows, it is useful to work with separate parts so that specific instruments can be changed, replaced, or built on without regenerating the whole piece.
This motivates multi-track generative models that produce stems and allow stem-level editing~\citep{rouard2025musicgenstem, strano2025stage}.

Recent works unify distinct musical tasks, including generation, partial generation (or stem imputation), and source separation, within a single generative framework~\citep{mariani2023msdm, postolache2024gmsdi, karchkhadze2025msgld, chae2025mge}. 
This unification leverages the insight that these tasks share a common generative objective, differing primarily in their conditioning contexts.
MSDM~\citep{mariani2023msdm} introduces an early unified diffusion framework in the waveform domain for four-source music generation and separation. 
Building on this line of work, MSG-LD~\citep{karchkhadze2025msgld} reformulates the framework as a Latent Diffusion Model (LDM)~\citep{rombach2022high}, where a pretrained autoencoder maps audio to a compressed latent space and diffusion-based denoising is performed in that latent domain~\citep{ho2020ddpm,song2020ddim}. 
However, both approaches assume a rigid architecture tied to a fixed four-instrument taxonomy (bass, drums, guitar, piano), which limits their applicability to open-domain settings.

To address these limitations, MGE-LDM~\citep{chae2025mge} extends unified diffusion modeling to multi-track music with variable stem sets, beyond a fixed instrument taxonomy through CLAP-based conditioning within an LDM framework.
While it supports total generation, partial generation, and text-conditioned single-target stem extraction within a single conditional diffusion framework, it synthesizes multiple stems through an iterative procedure, leading to substantial inference-time overhead.

\begin{figure}
    \centering%
    \includegraphics[width=1.0\linewidth, trim=15pt 0pt 0pt 0pt, clip]{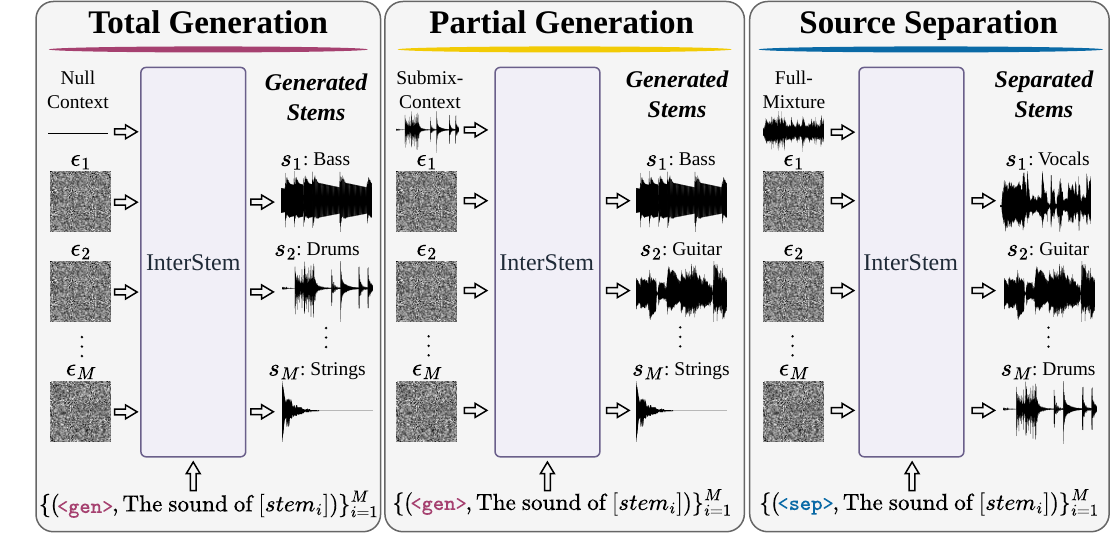}%
    \caption{%
    \textbf{High-level overview of \modelname.}
    \modelname\ unifies total generation, partial generation (stem imputation), and source separation for multi-track music with a variable stem count ($M$).
    Conditioned on a mixture context (null, sub-mixture, or full mixture), per-stem text prompts, and task indicators, the model generates or separates a synchronized set of stems in one diffusion sampling run.%
    }%
    \label{fig:overall_framework}%
    \vspace{-2mm}
\end{figure}

Most recently, STEMPHONIC~\citep{wu2026stemphonic} explores one-pass variable-stem generation. 
Instead of generating stems sequentially, it generates all stems in parallel and encourages synchronization by initializing co-occurring stems with a shared Gaussian noise latent. 
This shared-noise design can induce a global dependency among stems while avoiding the inference latency of iterative conditioning updates, which repeatedly generate one stem at a time and refresh the conditioning context (e.g., the sub-mixture) after each generated stem before generating the next.
However, the subsequent denoising trajectories remain independent, so inter-stem dependencies are mediated only implicitly through the shared initialization rather than being modeled explicitly during denoising. 
Moreover, STEMPHONIC focuses on stem generation and does not address unified modeling of source separation within the same framework.

In this paper, we present a unified diffusion framework that supports music generation, partial generation, and source separation with a DiT-based backbone, as described in \cref{fig:overall_framework}.
Given a mixture context and stem-specific conditions, the same backbone denoises multiple stem latents simultaneously. 
To promote musical coherence among parallel stems, we introduce an \ist\ (IST) layer, which enables explicit information exchange across stems in the latent space during denoising (see \cref{tab:unified_capability} for a comparison with prior methods).
In total-generation experiments, InterStem achieves higher \cclmix\  scores than a parameter-matched all-DiT variant using a STEMPHONIC-inspired shared-noise strategy. 
InterStem also achieves competitive performance across the three tasks and requires fewer parameters and lower inference compute than MGE-LDM. Code and audio samples are available online.\endnote{Code: \url{https://github.com/merlresearch/interstem}; audio examples: \url{https://merl.com/research/highlights/interstem}.}

We summarize our contributions as follows: 
\begin{itemize}
    \item We propose a unified latent diffusion framework for multi-track music generation, partial generation, and source separation, based on a 
    single DiT backbone, 
    and supporting joint modeling with a variable number of stems.
    \item 
    We propose the \ist\ (IST) to enable explicit cross-stem information exchange for multi-stem diffusion modeling, and further introduce Source-shared Rotary Positional Embedding (SRoPE) to improve IST, especially in the multi-stem setting, by providing better time-aligned cross-stem attention.
    \item \modelname\ achieves competitive or better performance with fewer parameters and lower inference-time compute than prior unified multi-track approaches.
\end{itemize}

\begin{table}[t]
\centering%
\footnotesize %
\setlength{\tabcolsep}{4pt} %
\begin{tabular}{@{}l c c c c c@{}}
\toprule
 & \multicolumn{3}{c}{Tasks} & 
 & 
 \multirow{3}{*}[-1.35ex]{\makecell[b]{Explicit\\multi-stem\\modeling}}
 \\
\cmidrule(lr){2-4}
 & Total & Partial &  & Var. &  \\
Model & Gen. & Gen. & Sep. & \#Stems &  \\
\midrule
MSDM     & \yes & \yes & \yes & \no  & \phantom{$^*$}\yes\phantom{$^*$} \\
MSG-LD    & \yes & \yes & \yes & \no  & \phantom{$^*$}\yes\phantom{$^*$}  \\
MGE-LDM   & \yes & \yes & \yes & \yes & \phantom{$^*$}\no$^*$ \\
STEMPHONIC & \yes & \yes & \no  & \yes & \phantom{$^*$}\no$^\dagger$ \\
InterStem (Ours)  & \yes & \yes & \yes & \yes & \phantom{$^*$}\yes\phantom{$^*$} \\
\bottomrule
\end{tabular}\vspace{1mm}
\begin{minipage}{\linewidth}
\footnotesize{\hspace{.2cm}
$^*$Iterative generation; $^\dagger$Noise-Sharing }
\end{minipage}%
\caption{Feature comparison of unified diffusion models for multi-track music. We summarize support for total generation (Total Gen.), partial generation (Partial Gen.), and source separation (Sep.), as well as variable stem cardinality and explicit multi-stem modeling during sampling.}%
\label{tab:unified_capability}%
\end{table}%

\section{Related Work}
\subsection{Audio and Music Generation}
Recent advancements in neural audio synthesis are largely driven by two widely used approaches: autoregressive modeling and diffusion probabilistic modeling.
Autoregressive models utilize discrete audio tokens obtained via vector quantization~\citep{van2017vqvae, zeghidour2021soundstream, defossez2022encodec, kumar2023dac} to model complex musical structures over time~\citep{borsos2023audiolm, agostinelli2023musiclm, copet2023musicgen}.
Parallel to this, diffusion models have emerged as a powerful paradigm, operating either directly in the waveform domain or within compressed latent spaces~\citep{chen2020wavegrad, kong2020diffwave, liu2023audioldm, chen2024musicldm}.
In particular, LDMs~\citep{rombach2022high} have proven effective for high-fidelity music generation, enabling the modeling of long-form temporal structures with reduced computational cost~\citep{evans2024stableaudio_fast, evans2024stableaudio_long, evans2025stableaudio_open}.
More recently, several works have explored controllable and interactive audio or music editing by building on autoregressive or latent diffusion backbones~\citep{wang2023audit, han2023instructme, zhang2024instructmusicgen}.

\subsection{Multi-track and Stem Generation}
Multi-track audio modeling extends beyond mixture synthesis, requiring the generation of individual stems that maintain harmonic and rhythmic consistency~\citep{xu2024msldm, wang2026synctrack, karchkhadze2024multimusicldm}.
MusicGen-Stem~\citep{rouard2025musicgenstem} adapts the autoregressive framework to jointly synthesize specific components, such as \textit{bass}, \textit{drums}, and the residual \textit{other} stem.
StemGen~\citep{parker2024stemgen} employs an iterative procedure, updating the conditioning context at each stage to generate stems sequentially.
Several recent works~\citep{nistal2024diffariff, nistal2024improvingdiffariff, pasini2024bassaccomp, strano2025stage} focus on accompaniment generation via partial context completion, generating complementary stems conditioned on a reference mixture.
While effective for coherence, these sequential dependencies inherently introduce inference latency that scales linearly with the number of stems.

Distinct from iterative per-stem generation, STEMPHONIC~\citep{wu2026stemphonic} adopts a parallel Diffusion Transformer (DiT)~\citep{peebles2023dit} formulation for variable-stem synthesis.
To enforce synchronization, it proposes \textit{noise sharing}: during training, co-occurring stems (stems from the same mixture instance) are perturbed with a shared Gaussian noise sample, and during inference all stems are initialized from a shared noise sample.
This shared-noise scheme encourages correlated denoising trajectories and enables one-pass generation of an arbitrary number of stems~\citep{ge2023preservecorrnoise}.
However, after initialization, the sampling process is performed independently per stem, and thus inter-stem coordination is induced only implicitly through the shared perturbation rather than explicit feature interaction during sampling.

\subsection{Joint Modeling of Separation and Generation}
While source separation has long been studied as a distinct problem, with strong discriminative models~\citep{luo2019convtasnet, defossez2021Hdemucs, luo2023bsrnn} and generative approaches~\citep{subakan2018gensep_generative, zhu2022gensep_music, jayaram2020gensep_genprior, kong2019gensep_single}, recent work has begun to jointly address multi-track music generation and source separation by unifying them within a single diffusion framework.
MSDM~\citep{mariani2023msdm} pioneered this by learning the joint distribution of contextual sources in the waveform domain, utilizing a Dirac delta-based posterior sampler for simultaneous generation and separation.
MSG-LD~\citep{karchkhadze2025msgld} extends this to the latent domain, adapting a U-Net architecture~\citep{ronneberger2015unet} to model a fixed set of four instrument stems.
These methods demonstrate the feasibility of unified modeling, but remain restricted to predefined instrument classes.

More flexible approaches aim to handle arbitrary sources.
GMSDI~\citep{postolache2024gmsdi} enables the modeling of a variable number of stems with text-based conditioning; however, it operates directly in the high-dimensional waveform domain, limiting its computational efficiency and performance.
MGE-LDM~\citep{chae2025mge} addresses class-specific constraints by introducing a class-agnostic unified diffusion framework built on a triplet of latent representations corresponding to the mixture, a sub-mixture, and an individual source.
The triplet corresponds to an additive decomposition in the waveform domain, where the mixture equals the sum of a sub-mixture and a target source; based on this triplet space, diverse tasks (total generation, partial generation, and source extraction) are formulated as conditional inpainting problems.
This strategy is applicable to generic multi-track datasets, but it also introduces notable inefficiencies.
First, the model predicts all three latent tracks for every task, although only a single task-relevant track is retained at the output and the other two are discarded, resulting in redundant channel usage and computation.
Second, multi-stem generation relies on an iterative sequential procedure that repeatedly decodes and re-encodes through autoencoder to update the sub-mixture condition, which becomes a major inference bottleneck.
These limitations motivate our approach: we enable parallel multi-stem generation and unified task coverage within a more compact latent formulation, using a single weight-shared DiT backbone across stems. 
Compared to the triplet-based design, our formulation reduces the DiT input channel dimension by a factor of three, leading to substantially lower computational overhead and a reduced parameter count, which we detail next.

\section{Method}
\label{sec:method}

\subsection{Unified Conditional Source Modeling}
We unify three tasks (total generation, partial generation, and separation) by casting them as a conditional generation of $M$ instrument stems.
Our model considers three conditions: 1) a task prompt $\ctask\in\{ \septask, \gentask \}$, 2) a context mixture $\xctx$, and 3) stem-wise semantic descriptors $\cprompt_m$, as illustrated in \cref{fig:overall_framework}.
The combination of $\ctask$ and $\xctx$ provides a unified task specification, while semantic descriptors allow us to go beyond a fixed set of stems.
We will explain the details of the conditions for each task one by one.

In the case of a separation task (indicated by task token $\ctask=\septask$), $M$ stems must be extracted from the context mixture $\xctx$ given by 
\begin{equation}
\xctx \leftarrow
\sum_{n=1}^{N} s_n,
\end{equation}
where $s_n$ is the waveform of the $n$-th stem composing the mixture, and $N \geq M$ denotes the number of stems in the mixture.
The semantic descriptors are the set of CLAP embeddings $\{\cprompt_m\}_{m=1}^M$ for the $M$ stems of interest,
computed from the description of the instrument label of each stem $p_m$  using a pre-trained CLAP encoder: $\cprompt_m = \mathrm{CLAP}(p_m)$.

In the case of a generation task ($\ctask=\gentask$), the $M$ stems are not included in $\xctx$ and must be generated based on the $M$ semantic descriptors (defined as in the separation task).
They are generated based on the descriptors alone in total generation, while partial generation (i.e., stem imputation) refers to an existing mixture of other stems:
\begin{equation}
     \xctx \leftarrow 
     \begin{cases}
     0 & \text{Total generation} \\
     \sum_{n=M+1}^{M+P} s_n & \text{Partial generation} \\
     \end{cases},
\end{equation}
where $P$ is the %
number of stems in $\xctx$, which does not need to be known at inference time.
At training time, we enforce $P=N-M$ to obtain consistent notations across tasks.

While these are the most practical scenarios and those used in evaluation, we consider during training a more general formulation further combining separation and generation, where we have separate task tokens $\{c^{\mathrm{task}}_m\}_{m=1}^M$ for each of the $M$ instrument stems, and some of the tokens need to be separated from an existing context mixture while others need to be generated from it. We describe the sampling procedure in \cref{sec:training}.

\begin{figure}[!t]
    \centering%
    \includegraphics[width=1.0\linewidth, trim=5pt 0pt 0pt 0pt, clip]{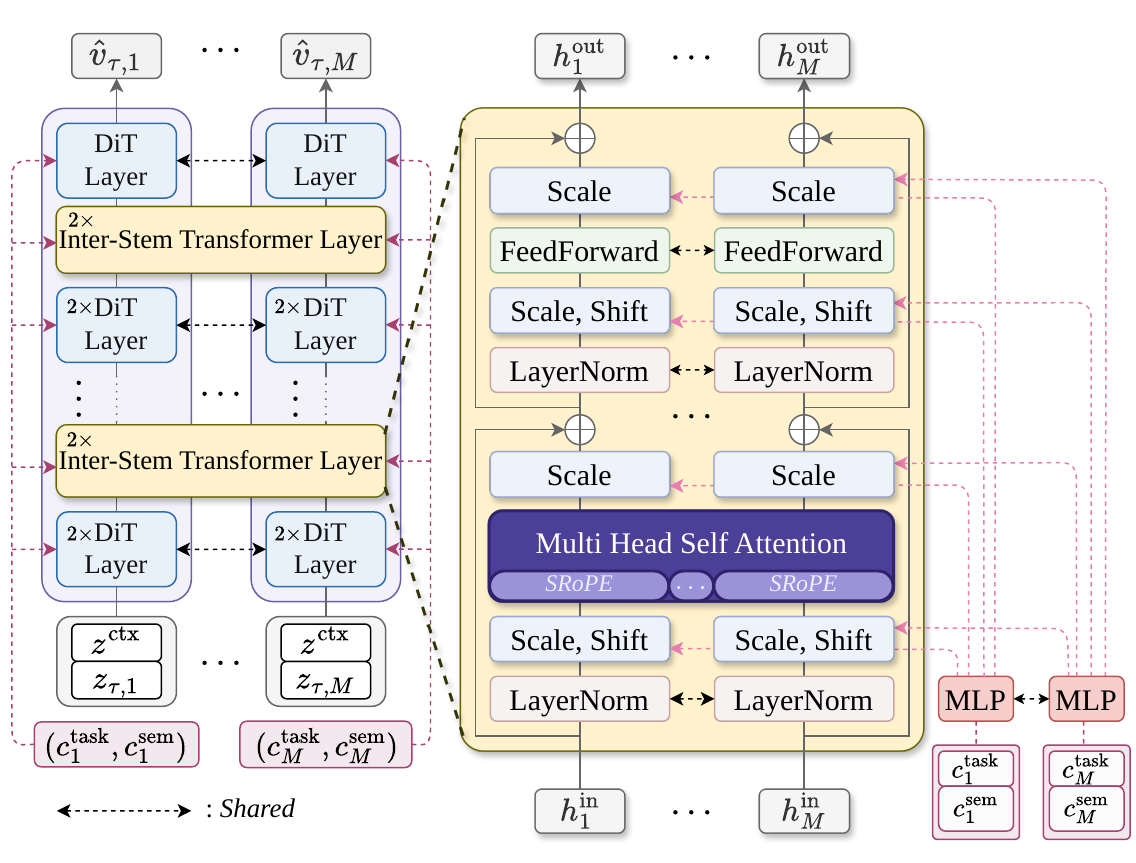}%
    \caption{%
    \textbf{Overall architecture of \modelname.}
    Given a variable number of stem latents $\{\ztm[\tau]\}_{m=1}^{M}$ with $\ztm[0]=\mathcal{E}(s_m)$, a stem-wise DiT with shared parameters is interleaved with IST blocks to enable explicit cross-stem modeling. 
    IST performs cross-stem self-attention with Source-shared RoPE (SRoPE) for temporal alignment and injects conditioning via stem-wise adaLN.
    }%
    \label{fig:ist_architecture}%
\end{figure}

\subsection{Latent Diffusion Parameterization}

Following LDMs~\citep{rombach2022high},
modeling is performed in the compressed latent space of a pre-trained
Variational AutoEncoder (VAE)~\citep{kingma2013autovae}.
Let $\mathcal{E}$ denote the VAE encoder.
The diffusion input is defined as
\begin{align}
\mathbf{Z}_0
=
\big[
\ztm[0][1],\dots,\ztm[0][M]
\big]
\in
\mathbb{R}^{M \times T \times C},
\end{align}
where $\ztm[0] = \mathcal{E}(s_m)\in\mathbb{R}^{T\times C}$ denotes the continuous VAE latent for the $m$-th stem.
Here, $T$ denotes the number of temporal frames (latent time steps) and $C$ the latent channel dimension.

Training follows the v-prediction parameterization~\citep{salimans2022progressive} as commonly adopted in recent music generation works~\citep{evans2024stableaudio_long, schneider2023mousai, chae2025mge}.
Gaussian noise is sampled as
\begin{align}
\mathrm{vec}(\boldsymbol{\epsilon}) \sim \mathcal{N}(\mathbf{0},\mathbf{I}),
\qquad
\boldsymbol{\epsilon} \in \mathbb{R}^{M \times T \times C},
\end{align}
and the diffusion time step is sampled as $\tau \sim \mathcal{U}([\tau_{\min},1])$, where the distribution is truncated at $\tau_{\min}$ for numerical stability.

A cosine noise schedule is adopted,
\begin{align}
\alpha_\tau &= \cos \left(\frac{\pi}{2}\tau\right), \quad
\sigma_\tau = \sin \left(\frac{\pi}{2}\tau\right),
\end{align}
yielding the forward noising process
\begin{align}
\mathbf{Z}_\tau
=
\alpha_\tau \mathbf{Z}_0
+
\sigma_\tau \boldsymbol{\epsilon}.
\end{align}
The velocity target under v-prediction is
\begin{align}
\mathbf{V}_\tau
=
\alpha_\tau \boldsymbol{\epsilon}
-
\sigma_\tau \mathbf{Z}_0 .
\end{align}
Parameters of the model $f_\theta(\mathbf{Z}_\tau,\tau,\condset)$ are optimized by minimizing
\begin{align}
\argmin_\theta
&\mathbb{E}_{\substack{
(\mathbf{Z}_0,\condset)\sim p_{\mathrm{train}}\\
\tau\sim \mathcal{U}([\tau_{\min},1])\\
\mathrm{vec}(\boldsymbol{\epsilon})\sim\mathcal{N}(\mathbf{0},\mathbf{I})
}}
\left[
\left\lVert
f_\theta(\mathbf{Z}_\tau,\tau,\condset)
-
\mathbf{V}_\tau
\right\rVert_F^2
\right], \\ 
\condset &=
\left(
\zctx,
\left\{\left(\ctask_m, \cprompt_m\right)\right\}_{m=1}^M
\right),\label{eq:condset}
\end{align}
where $\zctx=\mathcal{E}(\xctx)$ and $p_{\mathrm{train}}$ denotes the training distribution induced by the data construction and sampling procedure, which we describe in \cref{sec:training}.

With the trained model $f_\theta$, we sample multi-track latents 
$\hat{\mathbf{Z}}_0=
\big[
\hztm[0][1],\dots,\hztm[0][M]
\big]$
using the DDIM sampler~\citep{song2020ddim}.
Given a latent $\mathbf{Z}_\tau$, each reverse step is computed as
\begin{align}
\hat{\mathbf{V}}_\tau &= f_\theta\left(\mathbf{Z}_\tau,\tau,\condset\right),\\
\hat{\mathbf{Z}}_0 &= \alpha_\tau \mathbf{Z}_\tau - \sigma_\tau \hat{\mathbf{V}}_\tau,\\
\hat{\boldsymbol{\epsilon}}_\tau &= \sigma_\tau \mathbf{Z}_\tau + \alpha_\tau \hat{\mathbf{V}}_\tau,\\
\mathbf{Z}_{\tau'} &= \alpha_{\tau'} \hat{\mathbf{Z}}_0 + \sigma_{\tau'} \hat{\boldsymbol{\epsilon}}_\tau,
\label{eq:ddim_sampling}
\end{align}
where $\tau' < \tau$ follows a fixed uniform discretization of $[0,1]$.

\subsection{Joint Multi-Stem DiT with IST and SRoPE}

Our architecture builds on the Diffusion Transformer (DiT)~\citep{peebles2023dit} and is adapted for parallel multi-stem processing (\cref{fig:ist_architecture}).
For structural guidance, the context mixture latent $\zctx$ is mapped to the model dimension through a learnable linear projection and added to each stem's input embeddings at every time step.
For stem-specific conditioning, we project the task embedding $\ctask_m$ and the semantic CLAP embedding $\cprompt_m$ to the model dimension using learnable linear layers, and sum them to form a per-stem global condition.
This condition is injected through adaptive LayerNorm (adaLN)~\citep{ba2016layernorm, peebles2023dit} to modulate each transformer layer during sampling.
In addition, we prepend the diffusion-timestep embedding to each stem input. 
The architecture comprises alternating weight-shared DiT and IST layers. 
DiT layers are applied independently to each stem, whereas IST layers enable cross-stem information exchange through attention mechanisms.

\noindent\textbf{Inter-Stem Transformer (IST):}\,
Parallel per-stem sampling is computationally efficient, but musical coherence may benefit from explicit cross-stem interaction to align rhythm and harmony.
To this end, we introduce an \textit{\ist} (IST) layer, which is inserted at intermediate layers of the DiT backbone.
We take the per-stem hidden sequences, concatenate them in time along the time sequence axis to build a single long sequence spanning all stems, and then process this combined sequence with IST.
It applies multi-head self-attention over this global sequence, allowing each time step of each stem to attend to all other stems.
IST enables cross-stem communication for joint modeling of inter-stem dependencies, unlike independent parallel generation.

\noindent\textbf{Source-shared RoPE (SRoPE):}
Rotary Positional Embeddings (RoPE)~\citep{su2024roformer} have been widely adopted in audio transformers due to their strong empirical performance, including in music source separation~\citep{lu2024ropemusicsep} and speech separation~\citep{saijo2024tflocoformerrope}.
RoPE encodes \textit{relative} positional information by applying position-dependent rotations to queries and keys, thereby biasing attention as a function of relative offsets.
In IST, we flatten $M$ stem sequences and apply self-attention over the concatenated sequence.
If RoPE positions are assigned using the \textit{flattened} index, the induced relative offsets no longer reflect musical time: frames that are temporally aligned but belong to different stems become far apart in index space, whereas frames across stem boundaries appear artificially close.
This structured mismatch introduces an undesirable relative-position bias that hinders cross-stem coupling at corresponding time frames.

To remove this artifact, we introduce \srope\ (\sropeabb). %
Let $r^{\mathrm{RoPE}}(k)$ denote the RoPE rotation at flattened sequence index $k$.
We define SRoPE by
\begin{align}
    r^{\mathrm{SRoPE}}(k)
    =
    r^{\mathrm{RoPE}}(1 + ((k-1)\bmod T)),
\end{align}
i.e., it computes RoPE using the within-stem index obtained by wrapping the flattened sequence index $k$ every $T$ positions.
Consequently, frames corresponding to the same time step across stems receive identical RoPE rotations, facilitating temporally aligned cross-stem attention in IST layers.

\subsection{Unified Task Formulation and Variable-Stem Training}
\label{sec:training}

During training, we build training samples from mixtures and their associated stems in the training data.
To accommodate variable stem counts and heterogeneous instrumentation, we adopt a dynamic variable-stem training strategy following the batch sampling protocol of~\citep{saijo2025tuss}.
At each training step, we sample a target stem count $M \in [1, M_{\max}]$, where $M_{\max}$ denotes 
the maximum target stem count used during training, 
and 
sample a mixture from the training data, which comes with its $N$ associated stems (with $N\geq M$ ensured by padding, as detailed in \cref{subsec:exp_setup}).
We first construct a context mixture $\xctx$ by selecting a subset $S_{\mathrm{ctx}}\subseteq\{1,\ldots,N\}$ of stem indices and summing the corresponding waveforms to obtain a sub-mixture waveform, i.e., $\xctx=\sum_{i\in S_{\mathrm{ctx}}} s_i$ (with $\sum_{i\in\emptyset}s_i\equiv \mathbf{0}$).
To cover a wide range of context regimes, we sample $S_{\mathrm{ctx}}$ using a three-way protocol: $S_{\mathrm{ctx}}=\emptyset$ with probability $1/3$, $S_{\mathrm{ctx}}=\{1,\ldots,N\}$ with probability $1/3$, and a non-empty proper subset with probability $1/3$.
This serves as the mixture context provided to the diffusion model, ranging from the null signal (silence) to the full mixture.
We separately sample (again from the mixture's $N$ stems) $M$ target stems $\{s_m\}_{m=1}^{M}$ to be predicted, independently of the subset of stems used to form $\xctx$. 
We then assign a binary task token $\ctask_m$ to each target stem based on whether it is included in the sub-mixture context $\xctx$: if $s_m$ is included in $\xctx$ (i.e., the target source is present in the mixture context), we set $\ctask_m=\septask$, making that stem part of those that need to be separated, otherwise, we set $\ctask_m=\gentask$, making that stem part of those that need to be generated.

\section{Experiments}
\label{sec:experiments}

\subsection{Experimental Setup}\label{subsec:exp_setup}
We train and evaluate models under two data regimes.
We denote by \sbdgp\ a curated subset of Slakh2100~\citep{manilow2019slakh} restricted to four stems (bass, drums, guitar, and piano), matching the standard fixed-stem setting used in prior unified generation and separation work~\citep{mariani2023msdm,karchkhadze2025msgld}.
To evaluate variable-stem modeling beyond the fixed four-instrument setting, we train a separate model under the \multiset{} regime using the union of the training splits from full Slakh2100, MoisesDB~\citep{pereira2023moisesdb}, and MUSDB18~\citep{rafii2017musdb18}.

\subsubsection{Evaluation sets and segment selection}
For each data regime, we build evaluation sets from the corresponding held-out test splits.
All audio is segmented into 10.24\,s clips and filtered to reduce bias from silence-dominated segments.
Specifically, we compute short-term energy using 0.5\,s windows and mark a window as active if its energy exceeds $-35$\,dBFS.
We retain a segment only if active windows cover more than 50\% of the duration for each stem in the mixture, following a filtering procedure similar to~\citep{wu2026stemphonic}.

For \multiset, we retain Slakh2100 segments with at least 6 stems, and MUSDB18/MoisesDB segments with at least 2 stems.
For the generation task, we generate stems according to the stem label set of each reference segment.
For the \texttt{other} stem in MUSDB18, we sample 1--4 instrument labels from \{\texttt{piano}, \texttt{guitar}, \texttt{synths}, \texttt{strings}\} with a fixed random seed to ensure consistent label sampling across experiments.

\subsubsection{Partial generation protocols}
On \sbdgp, we evaluate all partial generation cases by selecting the target set as any non-empty proper subset of \{\texttt{bass}, \texttt{drums}, \texttt{guitar}, \texttt{piano}\}, yielding 14 target combinations.
In the \multiset\ setting, exhaustive enumeration of target subsets is infeasible because stem cardinality varies and can be large.
We therefore report three representative protocols: (i) generating \{\texttt{bass}, \texttt{drums}\} conditioned on the remaining stems (rhythmic completion), (ii) generating the remaining stems conditioned on \{\texttt{bass}, \texttt{drums}\} (harmonic/melodic completion), and (iii) a random-half protocol where, for each segment, stems are randomly partitioned into two groups of similar size and one group is generated conditioned on the other (general-purpose completion).
For MUSDB18, we report only protocol (i), since the dataset contains an aggregated \texttt{other} stem with ambiguous instrumentation labels.

\subsubsection{Model and training configurations}
We operate in the latent space of the Stable Audio autoencoder~\citep{evans2025stableaudio_open} and use the 16\,kHz mono checkpoint adopted in MGE-LDM~\citep{chae2025mge}.
All audio is downsampled to 16\,kHz, converted to mono, and cropped to 10.24\,s. The pretrained VAE encoder then maps each segment to a latent sequence with a temporal downsampling factor of 2048 and latent feature dimension of 64.

Our backbone contains 17 transformer layers, interleaving 9 stem-wise DiT layers and 8 IST layers in a repeating [2 stem-wise $\rightarrow$ 2 IST] pattern, followed by a final stem-wise DiT layer.
A stem-wise DiT layer applies a standard DiT block independently to each stem (with weights shared across stems). For brevity, we refer to this component as a \textit{DiT layer} in the remainder of the paper.
We set the model width to 512 with 16 attention heads, matching the per-track DiT width used in MGE-LDM while avoiding the triplet-based redundancy in its input representation.
We optimize with AdamW ($\beta_1=0.9$, $\beta_2=0.999$) using a learning rate of $5\times10^{-5}$, weight decay $10^{-3}$, and gradient clipping at 1.0.
We train separate models for the two data regimes, for 250k iterations on \sbdgp\ and 400k iterations on \multiset.

To keep computation per training step approximately constant, we impose a fixed stem budget $B_{\max}$, defined as the maximum total number of stems per batch.
We then set the number of mixture instances in the batch to
$B = \left\lfloor \frac{B_{\max}}{M} \right\rfloor.$
Each training step therefore processes $B$ mixtures with $M$ stems each, for a total of $BM$ stems processed in parallel.
Because training mixtures may contain a variable number of stems, we ensure that $N \ge M$ by padding with dummy silent stems when needed.
These dummy stems are then masked out in both the training loss and cross-stem attention.
We use $B_{\max}=256$ and $\tau_{\min}=0.02$ for numerical stability, and train on a single 48\,GB GPU.

We use CLAP embeddings~\citep{wu2023clap} as semantic stem descriptors.
To reduce the modality gap between audio- and text-derived conditions, we apply stochastic linear interpolation between (a) the CLAP audio embedding of the ground-truth stem and (b) the CLAP text embedding of its label (e.g., ``the sound of drums''), following~\citep{ma2024QryTextclapsep, chae2025mge}.
We set $M_{\max}=4$ for \sbdgp\ and $M_{\max}=8$ for \multiset.

\subsection{Baselines and Variants}

\noindent\textbf{Unified diffusion baselines:}\,
We compare against MSDM~\citep{mariani2023msdm}, MSG-LD~\citep{karchkhadze2025msgld}, and MGE-LDM~\citep{chae2025mge}.
Since MSDM and MSG-LD assume a fixed four-stem setting, we report their results only on \sbdgp.
MGE-LDM supports variable source cardinality and is evaluated on both \sbdgp\ and \multiset.
For fair comparison, we evaluate all baselines on the same filtered evaluation segments and use DDIM sampling~\citep{song2020ddim} with 100 steps for all methods, including ours.

\noindent\textbf{Architecture variant:}\,
To isolate the effect of explicit inter-stem interaction, we evaluate an \textit{all-DiT} variant in which all IST layers are replaced with (stem-wise) DiT layers.
We keep the total depth (17 layers) and all width/attention hyperparameters unchanged.
Since a DiT layer and an IST layer have matched parameter counts, this ablation provides a direct measure of the benefit of IST beyond independent per-stem sampling.

\noindent\textbf{Noise sharing variant:}\,
We could not directly evaluate STEMPHONIC~\citep{wu2026stemphonic} because neither its implementation nor pretrained checkpoints were publicly available, and its training relied on non-public datasets.
To examine one of its core coupling mechanisms, we implement a STEMPHONIC-inspired shared-noise all-DiT variant.
Co-occurring stems share a Gaussian noise sample during training and an initial noise sample during inference. 
This comparison examines the effect of shared-noise coupling within our all-DiT architecture. 
Unless stated otherwise, the all-DiT baseline is assumed to use noise sharing by default.
We also apply the same noise-sharing strategy to the IST-based model. 
In our experiments, noise sharing consistently improves the all-DiT variant, while it destabilizes training for the IST-based model: the diffusion loss initially drops and appears to converge rapidly, but then abruptly explodes, causing the run to diverge.
We therefore report the last stable checkpoint before divergence (15k iterations on \sbdgp\ and 25k iterations on \multiset).
We use the same noise initialization strategy at inference time as in training; in particular, methods labeled as noise-sharing start DDIM sampling from a shared Gaussian noise across stems.

\setcounter{dbltopnumber}{5}

\subsection{Evaluation Metrics}
We evaluate the three tasks defined in \cref{sec:method}: total generation, partial generation, and source separation.
All metrics are computed on decoded waveforms (16\,kHz mono) obtained by applying the VAE decoder to the generated latents.

\noindent\textbf{Generation quality:}\,
We evaluate generation quality using Fr\'echet Audio Distance (FAD)~\citep{kilgour2018fad} and Production Quality (PQ)~\citep{tjandra2025audiobox}.
For total generation, we compute FAD between the set of rendered mixtures obtained by summing generated stems and the set of reference mixtures.
For partial generation, following prior practice~\citep{donahue2023singsong, mariani2023msdm}, we mix the generated missing stems with the provided sub-mixture context and compute FAD between the resulting completed mixtures and the corresponding reference mixtures.
We use the CLAP music checkpoint for FAD features following~\citep{grotschla2025benchmarking}.
PQ is computed using Audiobox Aesthetics~\citep{tjandra2025audiobox} as a reference-free measure of production quality (higher is better; scores range up to 10).

\noindent\textbf{Inter-stem coherence:}\,
We evaluate harmonic and rhythmic consistency using COCOLA~\citep{ciranni2025cocola}, which measures compatibility between two audio signals (higher indicates stronger coherence).
For total generation, we define $\mathrm{COCOLA}_{\mathrm{mix}}$ as the average compatibility between each generated stem and the mixture of the remaining generated stems:
\begin{equation}
    \mathrm{COCOLA}_{\mathrm{mix}} = \frac{1}{M} \sum_{i=1}^{M} \mathrm{COCOLA}(\hat{s}_i, \hat{x}_{-i}),
\end{equation}
where $\hat{x}_{-i}=\sum_{j\in [M]\setminus\{i\}}\hat{s}_j$ denotes the mixture of all stems except $\hat{s}_i$.
For partial generation, we compute COCOLA between the mixture formed by summing the generated missing stems and the provided sub-mixture context, capturing how well the completion aligns with the given context.

\noindent\textbf{Source separation quality:}\,
We evaluate source separation by comparing extracted stems to the ground truth using two complementary full-reference metrics.
First, we report multi-scale log-mel L1~\citep{kumar2023dac}, which measures the $\ell_1$ distance between log-mel spectrograms computed at multiple analysis scales (LogMelL1, lower is better), a common spectral-domain evaluation for latent-domain separation models, where waveform-domain comparisons can be sensitive to phase mismatches.
Second, we report Zimtohrli~\citep{alakuijala2025zimtohrli}, a psychoacoustically grounded perceptual similarity metric computed with the official \texttt{mos\_from\_signals}\endnote{https://pypi.org/project/zimtohrli/} implementation (higher is better; upper-bounded by 5).
Both metrics are computed per stem and then averaged across stems and segments.
As an oracle upper bound, we additionally report Ideal Ratio Mask (IRM) performance using a Wiener-style masking function~\citep{erdogan2015phaseirm}.

\section{Results}

\begin{table}[t]
\sisetup{
detect-weight,
mode=text,
tight-spacing=true,
round-mode=places,
round-precision=0, %
table-format=4.1,
table-number-alignment=center
}
\centering
\footnotesize
{%
\begin{tabular}{lSS[table-format=3.1]SS[table-format=5.1]}
\toprule
 & \multicolumn{3}{c}{\textbf{Parameters} (M)} &  \\
 \cmidrule(lr){2-4}
{\makecell[l]{\\\textbf{Model}}} & {\makecell{Diffusion\\Backbone}} & {\makecell{Auxiliary\\Modules}} & {\makecell{\\\textbf{Total}}} & {\makecell{\textbf{Compute}\\(GMACs)}}\\
\midrule
MSDM    & 405.50  & \bfseries 0.0   & 405.50  & 12267.2 \\
MSG-LD  & 305.17  & 128.12 & 433.29  & 96227.3 \\
MGE-LDM & 1024.04 & 283.25 & 1307.29 & 30843.9 \\
\textbf{\modelname} &  \bfseries 100.0 & 283.25 & \bfseries 383.21 & \bfseries 3159.1 \\ %
\bottomrule
\end{tabular}
}
\caption{
Model size and 
inference-time compute for 4-stem generation.
We report parameter counts for the diffusion backbone, auxiliary modules (VAE and CLAP encoder, when used), and their total.
Compute is reported in GMACs for 100-step DDIM sampling, including VAE encoding/decoding overhead.
}
\label{tab:params}
\end{table}

\begin{table}[t]
\sisetup{
detect-weight,
mode=text,
tight-spacing=true,
round-mode=places,
round-precision=2,
table-format=2.2,
table-number-alignment=center
}
\centering
\footnotesize
{%
\setlength{\tabcolsep}{4pt}
\begin{tabular}{lc@{\hspace{4pt}}c SSS}
\toprule
\textbf{Model} & \makecell[b]{Noise sharing\\\citep{wu2026stemphonic}} & SRoPE & {\makecell[b]{FAD$\downarrow$\\($\times 10^{2}$)}} & {PQ$\uparrow$} & {$\mathbf{\mathrm{CCL}_{m}}$\,$\uparrow$} \\
\midrule
MSDM & -- & -- & 51.30 & 6.76 & 47.74 \\
MSG-LD & -- & -- & 23.24 & 6.02 & 47.91 \\
MGE-LDM & -- & -- & 11.87 & {\phantom{0}\underline{8.01}} & 57.76 \\ %
\midrule
All-DiT & \xmark & -- & 11.67 & 7.93 & 51.10 \\
All-DiT & \cmark & -- & 9.19 & 7.94 & 53.13 \\
\midrule
\modelname & \xmark & \xmark & \bfseries 7.88 & 7.99 & \underline{\tablenum{60.21}} \\ %
\modelname & \xmark & \cmark & {\phantom{0}\underline{8.69}} & \bfseries 8.02 & \bfseries 60.24 \\ %
\modelname & \cmark & \cmark & 57.58 & 7.33 & 53.78 \\
\midrule
GT & -- & -- & {--} & 8.03 & 63.64 \\
Cacophony & -- & -- & 8.85 & 7.67 & 48.82 \\
\bottomrule
\end{tabular}
}
\caption{\sbdgp\ total generation results (mixture-level). FAD values are reported scaled by $10^{2}$ for readability. Noise sharing denotes shared-noise initialization across stems during sampling. CCL$_m$ denotes $\mathrm{COCOLA}_{\mathrm{mix}}$.}
\label{tab:bdgp-total-gen-mix}
\end{table}

\subsection{Model Size and Inference-Time Compute}
\label{sec:results:efficiency}

\Cref{tab:params} summarizes model size and compute in Giga Multiply-Accumulate (GMAC) Operations for 4-stem synthesis.
We report parameter counts for the diffusion backbone, auxiliary (non-diffusion) components, and their total.
Auxiliary components include the VAE encoder/decoder and conditioning encoders (e.g., CLAP) when used.

Our model substantially reduces diffusion-backbone parameters compared to unified multi-track baselines.
The backbone has 100M parameters, which is 10.2$\times$ smaller than MGE-LDM (1024.04M).
Because we use the same auxiliary modules in this setup, the total parameter count is reduced by 3.4$\times$.

A similar trend holds for inference-time compute.
Our end-to-end cost is 9.8$\times$ lower than MGE-LDM and 30.5$\times$ lower than MSG-LD.
This gap is largely driven by differences in the diffusion backbone and conditioning pipeline: MGE-LDM additionally incurs overhead from its triplet-based formulation and sequential sub-mixture updating, which can require repeated VAE decoding and re-encoding during multi-stem synthesis, whereas our non-triplet formulation generates stems in parallel without iterative sub-mixture updates.

\subsection{Fixed-Stem Evaluation}
\label{sec:results:bdgp}

\noindent\textbf{Total generation:}\,
\Cref{tab:bdgp-total-gen-mix} reports mixture-level total generation results on \sbdgp.
Overall, \modelname\ achieves strong FAD, PQ, and \cclmix, outperforming unified diffusion baselines as well as the all-DiT variant.

We additionally report results for the aligned ground-truth set and a \textit{Cacophony} set constructed by mixing ground-truth stems sampled from different songs.
As expected, the ground-truth set provides an upper reference for PQ and \cclmix, whereas the Cacophony set yields substantially lower coherence, serving as a negative control for mismatched stem combinations.
Notably, the Cacophony set attains a non-trivial FAD value, consistent with FAD being a distributional embedding-distance metric that does not isolate cross-stem compatibility: although coherence is intentionally poor, the individual stems can still be realistic, so the rendered mixtures may remain relatively close to the reference distribution in embedding space compared to the generated mixture, 
despite being less coherent than mixtures with well-matched stems.
\cclmix\ clearly shows that the Cacophony set lacks coherence, serving as a lower bound, compared to GT as an upper bound, and generated stems showing higher \cclmix.

\begin{table}[t]
\centering
\setlength{\cmidrulekern}{1pt}  %
\footnotesize
\setlength{\tabcolsep}{1pt}
\resizebox{\linewidth}{!}
{%
\begin{tabular}{lcccccccc}
\toprule
 & \multicolumn{2}{c}{\bfseries Avg} & \multicolumn{2}{c}{\bfseries 1 Stem} & \multicolumn{2}{c}{\bfseries 2 Stems} & \multicolumn{2}{c}{\bfseries 3 Stems} \\
\cmidrule(lr){2-3}\cmidrule(lr){4-5}\cmidrule(lr){6-7}\cmidrule(lr){8-9}
\bfseries Model & FAD$\downarrow$ & CCL$\uparrow$ & FAD$\downarrow$ & CCL$\uparrow$ & FAD$\downarrow$ & CCL$\uparrow$ & FAD$\downarrow$ & CCL$\uparrow$ \\
\midrule
MSDM & 14.84 & 53.15 & 6.14 & 57.09 & 14.11 & 53.58 & 24.63 & 48.57 \\
MSG-LD &  \phantom{0}3.96 & 57.78 & 2.16 & 59.69 & \phantom{0}3.89 & 58.40 & \phantom{0}5.87 & 54.95 \\
MGE-LDM & \phantom{0}4.18 & 58.11 & 1.72 & 60.93 & \phantom{0}3.68 & 58.56 & \phantom{0}7.40 & 54.61 \\
\midrule
All-DiT & \phantom{0}2.86 & 58.20 & \underline{1.32} & 61.00 & \phantom{0}2.63 & 58.57 & \phantom{0}4.75 & 54.85 \\
\midrule
\makecell[l]{\modelname \\[-0.3em] \quad \textit{no \sropeabb}} &\phantom{0} \underline{2.63} & \textbf{58.39} & 1.39 & \textbf{61.05} & \phantom{0}\underline{2.45} & \textbf{58.84} & \phantom{0}\underline{4.15} & \textbf
{55.06} \\
\modelname &  \phantom{0}\textbf{2.30} & \underline{58.36} & \textbf{1.27} & \underline{61.01} & \phantom{0}\textbf{2.15} & \underline{58.81} & \phantom{0}\textbf{3.57} & \underline{55.03} \\
\midrule
GT &-- & 58.70 & -- & 61.58 & -- & 59.03 & -- & 55.33 \\
\bottomrule
\end{tabular}
}
\caption{
\sbdgp\ partial generation results, grouped by the number of target stems to generate (see \cref{sec:experiments} for the protocol).
We report FAD$\downarrow$ (scaled by $10^{2}$) and CCL (COCOLA$\uparrow$), where CCL is computed between the generated completion and the provided context. 
}
\label{tab:bdgp-partial-aggregated}
\end{table}

\begin{table}[t]
\centering
\footnotesize
{%
\begin{tabular}{l cc}
\toprule
\textbf{Model} & LogMelL1$\downarrow$ & Zimtohrli$\uparrow$ \\
\midrule
HDemucs~\citep{defossez2021Hdemucs} &  2.187 & 3.018 \\
MSDM &  3.320 & 2.775 \\
MSG-LD &  3.044 & 3.037 \\
MGE-LDM &1.863 & 3.440 \\
\midrule
All-DiT & 1.769 & \underline{3.497} \\
\midrule
\makecell[l]{InterStem\\[-0.3em] \quad \textit{no SRoPE}} & \underline{1.767} & 3.495 \\
\modelname  & \textbf{1.747} & \textbf{3.511} \\
\midrule
Oracle (IRM) & 1.820 & 3.993 \\
\bottomrule
\end{tabular}
}
\caption{\sbdgp\ source separation results averaged over the four stems.
We report multi-scale log-mel L1 (LogMelL1$\downarrow$) and Zimtohrli$\uparrow$; Oracle (IRM) denotes ideal ratio mask performance.
}
\label{tab:bdgp-separation-avg-only}
\end{table}

\begin{table*}[t]
\centering
\footnotesize
{%
\setlength{\tabcolsep}{4pt}
\begin{tabular}{lcc ccc ccc ccc ccc}
\toprule
& \multirow{2}{*}[-1.35ex]{\makecell[b]{Noise\\sharing}} & \multirow{2}{*}[-1.35ex]{\makecell[b]{SRoPE}} & \multicolumn{3}{c}{\bfseries Average} & \multicolumn{3}{c}{\bfseries Slakh} & \multicolumn{3}{c}{\bfseries MoisesDB} & \multicolumn{3}{c}{\bfseries MUSDB} \\
\cmidrule(lr){4-6}
\cmidrule(lr){7-9}
\cmidrule(lr){10-12}
\cmidrule(lr){13-15}
\bfseries Model& & & FAD$\downarrow$ & PQ$\uparrow$ & CCL$_m$\,$\uparrow$ & FAD$\downarrow$ & PQ$\uparrow$ & CCL$_m$\,$\uparrow$ & FAD$\downarrow$ & PQ$\uparrow$ & CCL$_m$\,$\uparrow$ & FAD$\downarrow$ & PQ$\uparrow$ & CCL$_m$\,$\uparrow$ \\
\midrule
MGE-LDM & -- & -- & 21.79 & 7.11 & \textbf{61.36} & 25.13 & 7.39 & \textbf{61.71} & 19.06 & 6.94 & \textbf{62.56} & 21.16 & 7.00 & \underline{59.80} \\
\midrule
All-DiT & \xmark & -- & 16.75 & 7.13 & 52.55 & 14.70 & 7.13 & 52.27 & 17.63 & 7.13 & 52.67 & 17.93 & 7.11 & 52.70 \\
All-DiT & \cmark & -- & 16.00 & 7.24 & 55.35 & 14.03 & 7.31 & 55.74 & 15.15 & \underline{7.19} & 55.66 & 18.81 & 7.21 & 54.64 \\
\midrule
\modelname & \xmark & \xmark & \underline{11.18} & \underline{7.45} & 60.79 & \phantom{0}\underline{5.60} & \underline{7.80} & 60.92 & \underline{10.69} & 7.17 & \underline{61.67} & \underline{17.24} & \textbf{7.39} & 59.79 \\
\modelname & \xmark & \cmark & \textbf{10.26} & \textbf{7.48} & \underline{61.26} & \phantom{0}\textbf{5.32} & \textbf{7.84} & \underline{61.24} & \textbf{10.65} & \textbf{7.23} & 61.36 & \textbf{14.80} & \underline{7.38} & \textbf{61.18} \\
\modelname & \cmark & \cmark & 64.28 & 5.42 & 53.84 & 71.90 & 5.29 & 52.69 & 62.13 & 5.46 & 55.62 & 58.83 & 5.52 & 53.22 \\
\midrule
GT & -- & -- & -- & 7.75 & 64.79 & -- & 7.83 & 65.08 & -- & 7.78 & 65.57 & -- & 7.63 & 63.71 \\
\bottomrule
\end{tabular}
}
\caption{
\multiset\ total generation results across datasets (mixture-level), with dataset-wise breakdowns and the overall average.
FAD values are reported scaled by $10^{2}$.
}
\label{tab:full-total-gen-all}
\end{table*}

\begin{table*}[t]
\centering
\footnotesize
{%
\setlength{\tabcolsep}{2.3pt}
\begin{tabular}{l cc cccccc cccccc cc}
\toprule
& \multicolumn{2}{c}{\bfseries All Datasets} & \multicolumn{6}{c}{\bfseries Slakh} & \multicolumn{6}{c}{\bfseries MoisesDB} & \multicolumn{2}{c}{\bfseries MUSDB} \\
\cmidrule(lr){2-3}
\cmidrule(lr){4-9}
\cmidrule(lr){10-15}
\cmidrule(lr){16-17}
& \multicolumn{2}{c}{Average} & \multicolumn{2}{c}{Gen BD} & \multicolumn{2}{c}{Given BD} & \multicolumn{2}{c}{Rand Half} & \multicolumn{2}{c}{Gen BD} & \multicolumn{2}{c}{Given BD} & \multicolumn{2}{c}{Rand Half} & \multicolumn{2}{c}{Gen BD} \\
\cmidrule(lr){2-3}
\cmidrule(lr){4-5}
\cmidrule(lr){6-7}
\cmidrule(lr){8-9}
\cmidrule(lr){10-11}
\cmidrule(lr){12-13}
\cmidrule(lr){14-15}
\cmidrule(lr){16-17}
{\bfseries Model} &  FAD$\downarrow$ & CCL$\uparrow$ & FAD$\downarrow$ & CCL$\uparrow$ & FAD$\downarrow$ & CCL$\uparrow$ & FAD$\downarrow$ & CCL$\uparrow$ & FAD$\downarrow$ & CCL$\uparrow$ & FAD$\downarrow$ & CCL$\uparrow$ & FAD$\downarrow$ & CCL$\uparrow$ & FAD$\downarrow$ & CCL$\uparrow$ \\
\midrule
MGE-LDM & \phantom{0}8.83 & \textbf{61.01} & \phantom{0}1.98 & 57.30 & \phantom{0}5.28 & \textbf{62.85} & \phantom{0}3.34 & \textbf{61.91} & 16.05 & 61.01 & 14.13 & \textbf{62.93} & 12.29 & 60.79 & \phantom{0}8.70 & \textbf{60.27} \\
\midrule
All-DiT & \phantom{0}3.95 & 60.86 & \phantom{0}\underline{0.61} & \underline{57.32} & \phantom{0}3.53 & 62.18 & \phantom{0}1.88 & 61.46 & \phantom{0}\textbf{5.18} & \textbf{62.15} & \phantom{0}6.83 & 61.73 & \phantom{0}\underline{4.57} & \underline{60.98} & \phantom{0}\underline{5.03}  & \underline{60.21} \\
\midrule
\makecell[l]{\modelname\\[-0.3em] \quad \textit{no SRoPE}}& \phantom{0}\underline{3.72} & \underline{60.96} & \phantom{0}\textbf{0.51} & \textbf{57.46} & \phantom{0}\underline{2.44} & 62.61 & \phantom{0}\underline{1.59} & \underline{61.83} & \phantom{0}\underline{5.29} & \underline{61.53} & \phantom{0}\underline{6.38} & \underline{61.99} & \phantom{0}4.80 & \textbf{61.22} & \phantom{0}\textbf{5.02} & 60.10 \\
\modelname & \phantom{0}\textbf{3.66} & 60.72 & \phantom{0}0.76 & 57.24 & \phantom{0}\textbf{2.08} & \underline{62.63} & \phantom{0}\textbf{1.43} & 61.74 & \phantom{0}5.79 & 61.24 & \phantom{0}\textbf{5.92} & 61.98 & \phantom{0}\textbf{4.36} & 60.73 & \phantom{0}5.26 & 59.46 \\
\midrule
GT & -- &62.18 & -- & 57.99 & -- & 62.61 & -- & 62.13 & -- & 63.90 & -- & 64.20 & -- & 62.72 & -- & 61.72 \\
\bottomrule
\end{tabular}
}
\caption{
\multiset\ partial generation results across datasets under the three protocols defined in \cref{sec:experiments}, reporting dataset-wise breakdowns and the overall average.
We report FAD$\downarrow$ and CCL (COCOLA$\uparrow$); FAD values are reported scaled by $10^{2}$.
}
\label{tab:full-partial-gen-all-in-one}
\end{table*}

\begin{table*}[t]
\centering
\footnotesize
{%
\setlength{\tabcolsep}{4pt}
\begin{tabular}{l cc cc cc cc}
\toprule
& \multicolumn{2}{c}{\bfseries Average} & \multicolumn{2}{c}{\bfseries Slakh} & \multicolumn{2}{c}{\bfseries MoisesDB} & \multicolumn{2}{c}{\bfseries MUSDB} \\
\cmidrule(lr){2-3}
\cmidrule(lr){4-5}
\cmidrule(lr){6-7}
\cmidrule(lr){8-9}
\bfseries Model & LogMelL1$\downarrow$ & Zimtohrli$\uparrow$ & LogMelL1$\downarrow$ & Zimtohrli$\uparrow$ & LogMelL1$\downarrow$ & Zimtohrli$\uparrow$ & LogMelL1$\downarrow$ & Zimtohrli$\uparrow$ \\
\midrule
HDemucs$^\dagger$ &  -- & -- & -- & -- & -- & -- & 3.525 & 2.459 \\
MGE-LDM & \textbf{3.407} & 2.540 & \textbf{4.528} & 2.427 & \textbf{2.565} & 2.709 & \textbf{3.129} & 2.485 \\
\midrule
All-DiT & 3.572 & \textbf{2.615} & 4.824 & 2.550 & \underline{2.713} & \textbf{2.787} & 3.180 & \textbf{2.509} \\
\midrule
\makecell[l]{\modelname \\[-0.3em] \quad \textit{no SRoPE}} &  3.770 & 2.598 & 4.792 & \underline{2.590} & 3.312 & 2.716 & 3.205 & 2.488 \\
\modelname &  \underline{3.559} & \underline{2.614} & \underline{4.636} & \textbf{2.596} & 2.890 & \underline{2.744} & \underline{3.149} &\underline{2.504} \\
\midrule
Oracle (IRM) & 1.604 & 3.997 & 2.205 & 3.850 & 1.184 & 4.180 & 1.422 & 3.962 \\
\bottomrule
\end{tabular}
}
\caption{
\multiset\ source separation results across datasets.
We report LogMelL1$\downarrow$ and Zimtohrli$\uparrow$, averaged over separated stems within each dataset; \enquote{Average} columns report the mean of the per-dataset averages.
$^\dagger$ HDemucs~\citep{defossez2021Hdemucs} is trained solely on MUSDB18. %
}
\label{tab:full-separation-all}
\end{table*}

Variants clarify the impact of explicit cross-stem interaction.
Compared to the all-DiT variant, \modelname\ improves \cclmix, suggesting that IST enhances coordination beyond independent per-stem sampling.
Noise sharing improves the all-DiT variant, but training the IST-based model with noise sharing is unstable and diverges early; the last stable checkpoint performs poorly.
Finally, \sropeabb\ exhibits a trade-off on \sbdgp: removing \sropeabb\ yields lower FAD, while enabling \sropeabb\ achieves the best PQ and \cclmix.
Overall, the effect is relatively modest in this setting, likely because \sbdgp\ is comparatively simple, using synthetic data with a fixed four-stem taxonomy.

\noindent\textbf{Partial generation:}\,
\Cref{tab:bdgp-partial-aggregated} summarizes partial generation results on \sbdgp\ across all 14 non-empty proper target subsets (e.g., from \{\texttt{bass}\} to \{\texttt{drums}, \texttt{guitar}, \texttt{piano}\}), grouped by the number of generated stems.
Overall, \modelname\ improves FAD over unified diffusion baselines for most target subsets, indicating higher-quality completion under partial sub-mixture conditioning.
Compared to the all-DiT variant, performance is largely similar, especially for COCOLA because the context mixture provides a strong conditioning context; however, \modelname\ yields clearer gains when completing multiple missing stems, where coordination among generated targets becomes more important.

\setcounter{dbltopnumber}{3}

\begin{figure*}[t]
    \centering%
    \begin{minipage}[b]{0.49\linewidth}
        \centering
        \includegraphics[width=\linewidth]{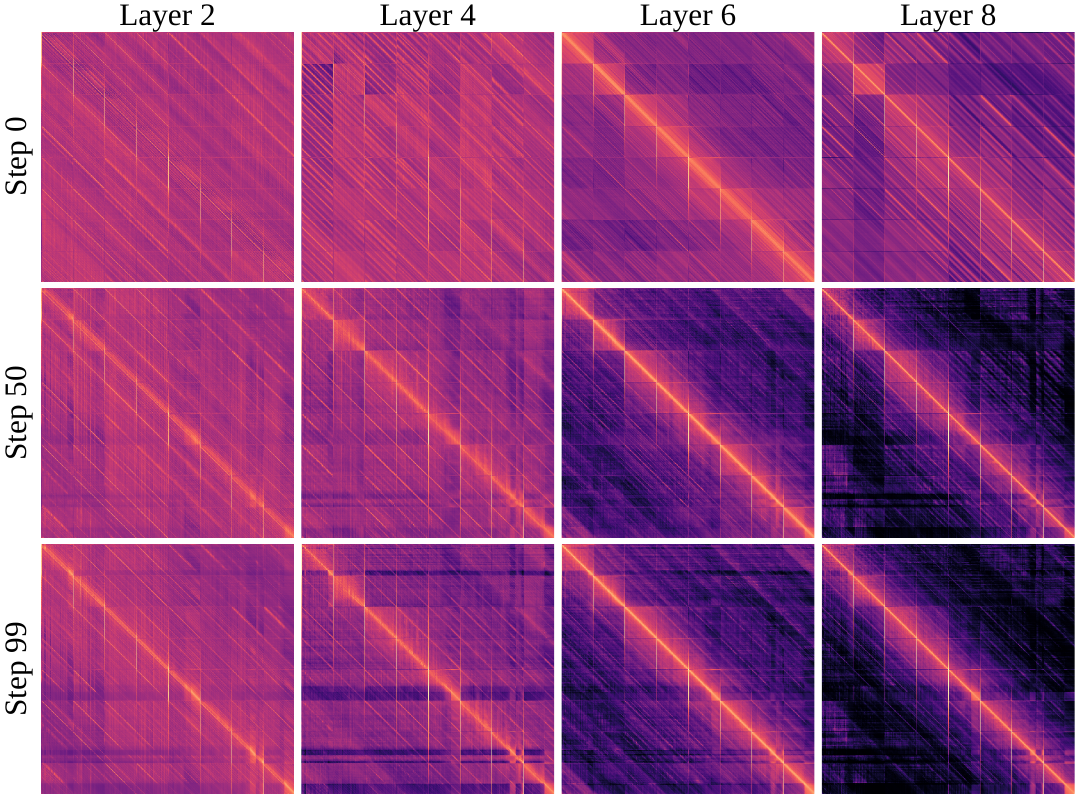}
        \centerline{\footnotesize (a) Without SRoPE}
    \end{minipage}%
    \begin{minipage}[b]{0.49\linewidth}
        \centering
        \includegraphics[width=\linewidth]{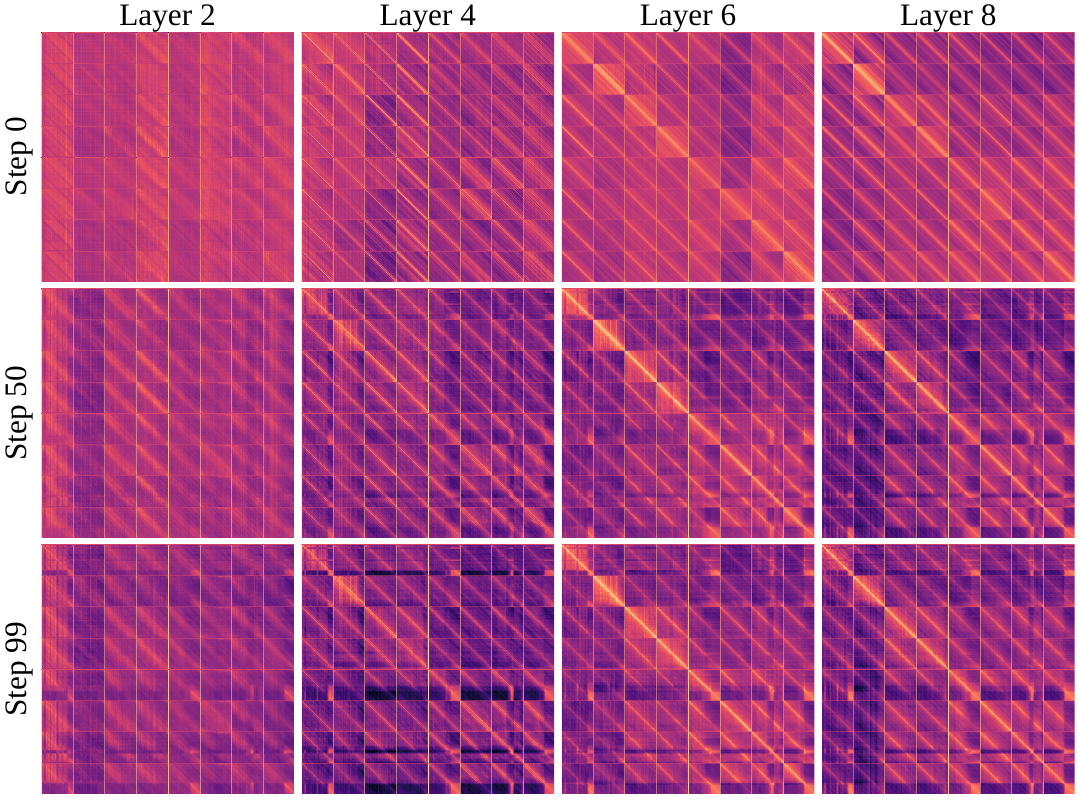}
        \centerline{\footnotesize (b) With SRoPE}
    \end{minipage}%
    \caption{\textbf{IST attention maps.} Cross-stem multi-head self-attention weights from IST layers for an 8-stem total-generation sample. In each heatmap, rows (queries) and columns (keys) correspond to flattened stem-wise latent frames, visualizing how attention is distributed across stems and time during sampling (log-scale). Across the figure, columns correspond to the first IST layer from each interleaved IST block (the network alternates two DiT layers and two IST layers), ordered from earlier to later in the backbone, and rows correspond to sampling steps. (a) IST without \srope\ and (b) IST with \srope.}%
    \label{fig:correlation_analysis}%
\label{fig:ist_attn_map}%
\end{figure*}

\begin{figure}[t]
    \centering%
    \includegraphics[width=0.95\linewidth]{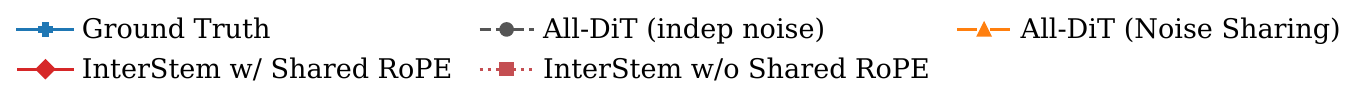}
    \begin{minipage}[b]{0.49\linewidth}%
        \centering
        \includegraphics[width=\linewidth]{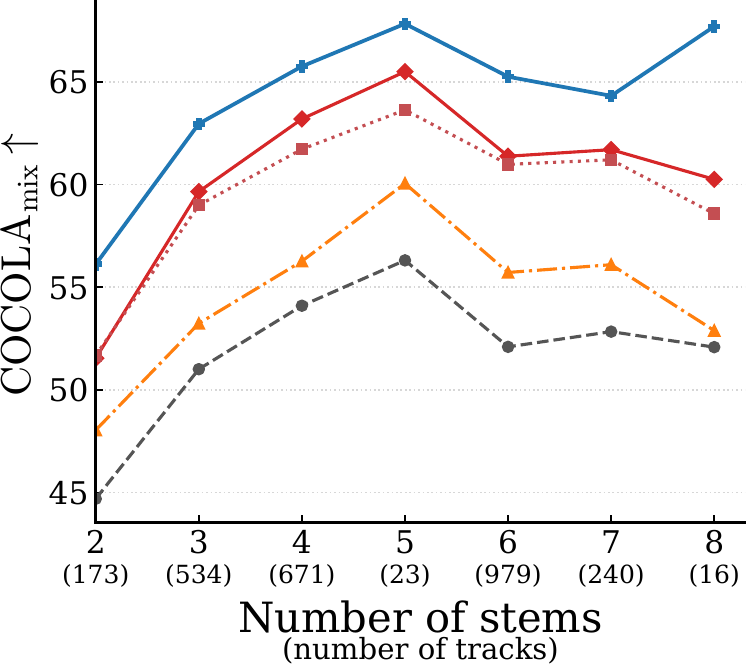}
        \centerline{\footnotesize (a) \cclmix $\uparrow$ results}
    \end{minipage}%
    \hfill %
    \begin{minipage}[b]{0.49\linewidth}%
        \centering
        \includegraphics[width=\linewidth]{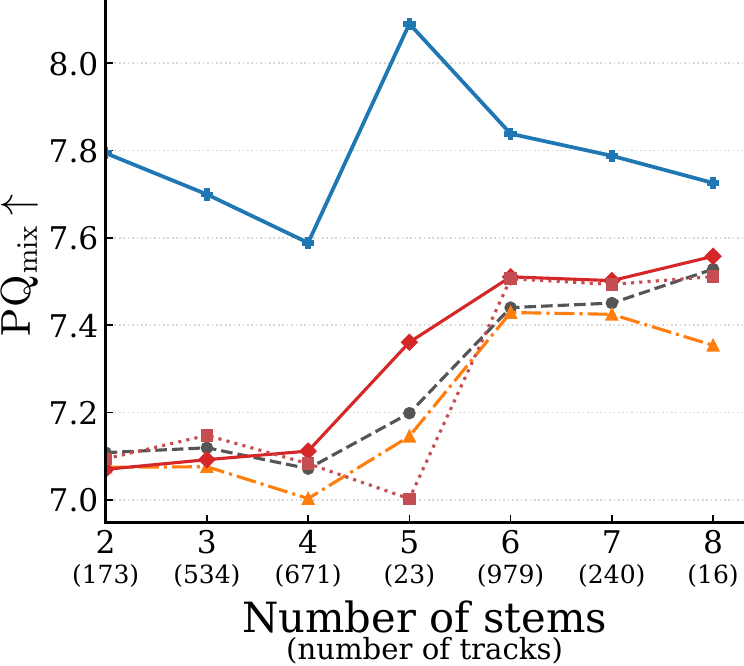}
        \centerline{\footnotesize (b) PQ $\uparrow$ results}
    \end{minipage}%
    \caption{\textbf{\cclmix\ and PQ vs.\ number of generated stems on \multiset.}
    In the total generation setting on \multiset, we plot \cclmix\ (left) and PQ (right) as a function of the number of stems generated jointly.
    ``Ground Truth'' denotes metric values computed on the reference-set mixtures. 
    The x-axis denotes the number of simultaneously generated stems, and the value in parentheses indicates the number of generated mixtures evaluated for each setting.%
    }%
\label{fig:met_vs_nstems}%
\end{figure}%

\noindent\textbf{Source separation:}\,
\Cref{tab:bdgp-separation-avg-only} compares source separation quality averaged over the four stems.
\modelname\ achieves strong separation performance under both multi-scale LogMelL1 and Zimtohrli, suggesting that explicit cross-stem interaction does not degrade separation and can improve perceptual similarity. Enabling \sropeabb\ further improves both metrics.

\subsection{Variable-Stem Evaluation}
Under \multiset, we focus comparisons on variable-stem unified baselines (primarily MGE-LDM) and our architectural variants.
Consistent with \sbdgp, noise sharing is unstable and collapses during training.
We hypothesize that, in the presence of IST, shared-noise perturbations in the forward process can introduce a shortcut that encourages canceling correlated noise across stems (e.g., by differencing co-occurring corrupted stems), which may destabilize optimization.

\noindent\textbf{Total generation:}\,
\Cref{tab:full-total-gen-all} reports mixture-level total generation results under \multiset, including dataset-wise breakdowns and their average.
Across datasets, \modelname\ achieves lower FAD than MGE-LDM while maintaining comparable \cclmix, indicating improved mixture-level quality without degrading cross-stem compatibility.
All-DiT remains competitive, and noise sharing benefits the all-DiT variant; however, \modelname\ attains the best overall performance across metrics.
\sropeabb\ is particularly effective under \multiset, where stems are more heterogeneous and stem cardinality is larger than in \sbdgp.

\noindent\textbf{Partial generation:}\,
\Cref{tab:full-partial-gen-all-in-one} summarizes partial generation results under the three protocols described in \cref{sec:experiments}.
Overall, \modelname\ improves FAD over MGE-LDM while maintaining comparable COCOLA scores across protocols and datasets.
Consistent with \cref{sec:results:bdgp}, the gap between \modelname\ and all-DiT is small for partial generation, likely due to the strong constraints imposed by the provided context, particularly in the two-stem completion case (\{\texttt{bass}, \texttt{drums}\}).
In this setting, applying \sropeabb\ yields limited additional gains.
However, in higher-diversity completion settings such as completing the complementary set given \{\texttt{bass}, \texttt{drums}\} and the random-half protocol, \modelname\ yields more consistent FAD improvements, and \sropeabb\ further improves FAD.

\noindent\textbf{Source separation:}\,
\Cref{tab:full-separation-all} compares source separation results, averaged over stems, for each dataset.
Under \multiset, MGE-LDM achieves the lowest LogMelL1, while \modelname\ attains competitive Zimtohrli.
Applying \sropeabb\ to \modelname\ consistently improves separation performance across datasets and metrics.
Compared to all-DiT, \modelname\ performs similarly overall, slightly outperforming on Slakh2100 but slightly underperforming on MoisesDB.
This is expected, as separation does not require cross-stem synchronization. Our goal was thus to maintain separation quality on par with all-DiT rather than to improve it.

\noindent\textbf{SRoPE effect on cross-stem communication:}
\Cref{fig:ist_attn_map} visualizes IST attention while jointly sampling 8 stems in the total generation setting.
Without \sropeabb, attention concentrates near the main diagonal, suggesting that each latent frame primarily attends to nearby positions in the \textit{flattened} sequence; consequently, cross-stem attention to time-aligned frames is attenuated because such pairs can be far apart under flattened relative-position indexing.
With \sropeabb, attention exhibits clearer cross-stem structure, with increased mass along bands parallel to the main diagonal corresponding to temporally aligned frames across stems, indicating improved time-aligned cross-stem communication.
Moreover, without \sropeabb, attention is biased toward stems that are adjacent in the flattened ordering, whereas \sropeabb\ yields a more balanced attention distribution across stems.

\Cref{fig:met_vs_nstems} quantifies the impact of \sropeabb\ on \multiset\ as the number of jointly generated stems increases.
InterStem with \sropeabb\ is comparable to or better than the variant without \sropeabb\ for \cclmix\ when generating $\geq 3$ stems, and for PQ when generating $\geq 4$ stems, suggesting that \sropeabb\ becomes increasingly beneficial in higher-cardinality parallel generation.
Notably, InterStem outperforms the all-DiT baselines in most settings, and the all-DiT variant with noise sharing degrades substantially as the number of generated stems increases.
In particular, for 8-stem generation, noise sharing yields similar {\cclmix} to independent noise and substantially worse PQ, highlighting the limitations of purely implicit coupling and motivating explicit cross-stem modeling via IST.

Listening to the example sounds provided in the accompanying demo reveals qualitative differences that complement the aggregate metrics. MGE-LDM can produce well-aligned outputs, consistent with its strong COCOLA score in Table~\ref{tab:full-total-gen-all}, but the perceptual quality varies substantially across examples, in line with its relatively poor FAD. 
All-DiT with independent noise often produces plausible individual stems, but their combination lacks musical alignment. 
Shared noise provides only a marginal improvement in alignment; the stems often remain poorly aligned, and their individual quality appears somewhat lower.
In the accompanying demo, the proposed InterStem more consistently produces convincing individual stems that combine into coherent, musically aligned mixtures.

\section{Limitations and Future Work}
\label{sec:limitations}

Our framework is designed for unified multi-stem generation, partial generation, and separation, but several practical limitations remain.
Most notably, our experiments use a 16\,kHz mono autoencoder and short training segments (10.24\,s). Moreover, the time-axis concatenation used in IST may hinder scaling our model to substantially longer-duration music generation~\citep{evans2024stableaudio_long}.

A second limitation concerns conditioning and supervision.
We rely on CLAP-based descriptors to specify stem semantics, and the quality of these descriptors can vary across domains and stem taxonomies, particularly for rare or ambiguous sources.
In addition, training assumes access to multi-stem supervision, which restricts applicability when stem annotations are missing, noisy, or not aligned with the target taxonomy.

Future work includes scaling to stereo and higher sample rates with higher-capacity audio autoencoders and large pre-trained text-to-audio backbones~\citep{evans2025stableaudio_open}, and exploring IST as a modular interaction component when adapting pretrained generators to coherent multi-stem synthesis.
Another direction is improving conditioning by incorporating richer stem- and mixture-level descriptions or metadata from audio-language models~\citep{ghosh2026musicflamingo}.

\section{Conclusion}
\label{sec:conclusion}

We presented \modelname, a unified latent diffusion framework for multi-stem music generation, partial generation, and source separation.
\modelname\ enables parallel multi-stem synthesis with a weight-shared DiT backbone, augmented with explicit cross-stem interaction via the IST and temporally aligned attention through Source-shared RoPE.
Across both fixed-stem and variable-stem settings, we showed that \modelname\ achieves competitive performance on all three tasks while substantially reducing parameter count and inference-time compute relative to prior unified diffusion baselines.
We also showed that %
explicit modeling of cross-stem dependency while sampling with IST worked better than implicit modeling with noise sharing.

\theendnotes
\ifreview\else
\renewcommand{\chaemark}{}
\begin{authoraff}[AUTHOR AFFILIATIONS]
\end{authoraff}
\fi
\clearpage
\bibliographystyle{apaTISMIR}
\bibliography{references}
\label{endPage_Label}
\end{document}